%% file: main.tex
\documentclass[acmsmall,nonacm]{acmart}
\usepackage{array}
\newcommand{\tabinput}[1]{\csname @@input\endcsname #1 }

\newcommand{\E}{\mathbb{E}}
\newcommand{\artifactdoi}{10.5281/zenodo.25582902}
\usepackage{tikz}
\begin{document}
\title{Sharp Bounds on Entity Counts from B-Cubed Scores}
\author{Prashant Chaudhary}
\orcid{0009-0001-1980-109X}
\email{prashant@prashantchaudhary.com}
\affiliation{\institution{Independent Researcher}\city{Santa Clara}\state{CA}\country{USA}}
\author{Kapil Khandelwal}
\orcid{0000-0002-5748-6019}
\email{kapil.khandelwal@nd.edu}
\affiliation{\department{Department of Civil and Environmental Engineering and Earth Sciences}\institution{University of Notre Dame}\city{Notre Dame}\state{IN}\postcode{46556}\country{USA}}
\begin{abstract}
Entity resolution systems are graded on precision and recall, and their output is then used to count. We show how much the grades say about the count. For a fixed reported partition with record-weighted B-cubed precision and recall, we derive bounds on the number of true entities that are sharp under replication. They stay sharp when only the largest cluster size and a few size frequencies are disclosed, because one completion of the missing histogram gives both endpoints. A second bound uses the fact that counts on a single file are integers. On public benchmark files, 46 of 128 matching settings with F1 of at least .90 miscount the entities by more than 5\%. We turn the bounds into a reporting rule of fourteen numbers. Across all our settings it proves 141 miscounts, against 149 for the full histogram. Newer matchers do not close the gap, and a careful choice of threshold does not either. With thresholds tuned on labeled data, a pretrained embedding and a fine-tuned classifier still miss in 72 of 333 high-scoring outputs, and the rule proves none of them. Slight errors are the hard ones, and they need an audit. A uniform sample of records bounds the count with no assumption about entity size, provided each sampled entity is fully resolved. In simulated samples of entities, adding the scores gave no detectable gain.
\end{abstract}
\maketitle

\section{Introduction}
A matching system scores .923 on precision and .999 on recall. Can its count still be wrong by more than 5\%? On a catalog of 9,763 music records it is. The system reports 8,772 distinct discs, the true number is 9,508, and nothing printed on the scorecard says so.

That gap matters because the count is often the whole reason for matching the records. A registry matches to count people. A bibliographic database matches to count works. Precision and recall grade the matches, and the reader is left to assume that good matches make a good count. They do not have to. We ran 312 matching settings over six public benchmark files. (By a file we mean one collection of records to be matched, the usual term in record linkage.) Of those settings, 128 reached an F1 of at least .90, and 46 of the 128 miscounted the entities by more than 5\%. Between .90 and .95, every single setting did.

These are B-cubed scores. For each record, precision is the share of its reported group that truly belongs with it, and recall is the share of its true group that was reported with it. Both are averaged over records, and F1 is the harmonic mean of the two averages.

This paper shows how to catch such errors from the report itself, without knowing the true count. For the catalog above, seven more numbers settle the matter. One is the size of the largest reported group. The others say how many groups have two records, how many have three, and so on up to seven. Arithmetic that fits on one page then puts the true count above 9,238. The reported 8,772 is too low by more than 5\% for every truth that fits the report. Section~\ref{sec:cddb} does the calculation. The two scores also give a rough guess at the truth, with no guarantee. Multiply recall minus precision by the number of records and add the reported count. Here that gives 9,514.

The method also shows when a report cannot settle the question, and that is just as useful to know. Raise the matching threshold on the same catalog and F1 climbs from .9596 to .9710. The count is still wrong by 5.57\%. This time even the complete list of group sizes leaves the verdict open.

\subsection{Where the question came from}
We did not set out to write about partitions. We set out to fix an advertising problem. The first author has spent more than twenty years building advertising products, in connected television, programmatic buying and identity. In that business a vendor sells an \emph{identity graph}, which groups devices and email addresses into the people believed to own them. The buyer gets precision and recall for the grouping. Then the buyer uses the graph to count. Reach is a count of people. Average frequency is impressions divided by that count. A frequency cap is a rule applied to every person the graph believes in. If the graph miscounts people, all three inherit the error, and money moves on all three.

So our question was a practical one. If a graph's precision and recall are known, how wrong can reach be? We looked for the calculation and did not find it published. The trade doesn't connect the two either. A 2026 buyer's guide from the Coalition for Innovative Media Measurement defines precision and recall against a truth set, and elsewhere tells buyers to ask how many individuals a vendor can identify among their matched records \citep{cimm2026}. It never says what the first answer implies about the second. The guide scores matches one at a time. Our bounds need the B-cubed version, so a buyer has to ask for it. We came to see that nothing sensible could be said about reach until somebody did the mathematics of the count, and that the mathematics had nothing to do with advertising. A device is a record. A person in the graph is a reported cluster. A real person is a true entity. The same theorem serves a hospital, a patent office or a music catalog, so we wrote it for all of them.

\subsection{One scorecard, two truths}
Merging two entities lowers a count and splitting one raises it. The errors can cancel, and a pair of averages cannot tell you whether they did. Table~\ref{tab:opening} makes the point with twelve records. The system reports six pairs. Under Truth I there are five entities, so the system overcounts. Under Truth II there are seven, so it undercounts. Both truths give precision $3/4$ and recall $2/3$. No amount of staring at the scorecard will separate them. We show that five and seven are the extreme counts, so the reader at least knows how far the damage can go.

\begin{table}[h!]
\caption{One reported partition of twelve records. Letters denote true entities within a row. Each column under a cluster number contains the labels of its two records.}\label{tab:opening}
\centering
\begin{tabular}{lccccccccc}\toprule
 & \multicolumn{6}{c}{Reported cluster} & \multicolumn{2}{c}{B-cubed} & True\\
\cmidrule(lr){2-7}\cmidrule(lr){8-9}
Truth & 1 & 2 & 3 & 4 & 5 & 6 & Prec. & Rec. & count\\\midrule
I  & AA & BB & CC & DE & DE & DE & $3/4$ & $2/3$ & 5\\
II & AA & AA & AA & BC & DE & FG & $3/4$ & $2/3$ & 7\\\bottomrule
\end{tabular}
\end{table}

Advertising has its own versions of this cancellation. One video player reports the right total of completed ads while miscounting two of the three \citep{chaudhary2026vast}. In a synthetic study of ad breaks, a shortcut that misjudges 39.76\% of cases still puts overall reach at 41.64\%, against a true 42.68\% \citep{chaudhary2026dai}.

\subsection{What we prove and what we found}
Fix a reported partition and its two scores. Theorem~\ref{thm:base} gives the sharp range of counts when only the totals are known, and Theorem~\ref{thm:main} gives it when the full list of cluster sizes is known. Sharp here means sharp when the file is replicated, which Section~\ref{sec:base} defines. Theorem~\ref{thm:partial} covers the practical case in between. Given the largest cluster size and the frequencies of any smaller sizes chosen in advance, a single completion of the missing sizes delivers both extreme counts. The reader does not have to search over the histograms that were withheld.

A short list turns out to be nearly as good as the whole one. On the benchmark files 226 of the 312 counts missed by more than 5\%. The full histogram proves 149 of them wrong. The largest size plus the frequencies of sizes two through ten proves 141. Most of those are poor outputs, with 104 of the 141 at F1 below .80. Among the 46 failures at F1 of at least .90, the short list proves 23. Section~\ref{sec:rule} turns this into a rule for what an evaluator should publish. It comes to fourteen numbers, all but two of which can be read off the system's own output.

The gap is not an artifact of an old matcher. We repeated the test with a pretrained embedding and a fine-tuned classifier on held-out entities, and 61 of 240 high-scoring settings still missed by more than 5\% (Section~\ref{sec:current}). New random splits of the entities gave the same picture every time.

We also report where the method runs out. Of the 28 failures between 5\% and 10\%, it proves five. When a current matcher's threshold is tuned on labeled data, six of 31 high-scoring outputs still miss in our main run, and the report proves none of the six. A report can expose a bad count. It seldom exposes a slightly bad one.

\paragraph{Method.} The engine is a marking argument. Pick one record at random inside each true entity and put a mark on the piece of the entity that contains it. The number of marks is then the number of entities, and the expected marked mass, divided by the number of records, is recall. Precision depends only on how each reported cluster is cut into pieces. The three quantities we care about (precision, recall and the count) therefore become three sums over reported clusters, one cluster at a time. Finding the smallest or largest count is then a small linear program with two prices, one for recall and one for precision. The upper bound has a closed form. The lower bound comes with a certificate that anyone can check in exact fractions.

\section{Related work}
\paragraph{Evaluation and downstream use.}
\citet{hassanzadeh2009} evaluate a dozen clustering algorithms. Taking connected components at the threshold with the best F1 gave an average of 994 clusters for 500 underlying entities, at a weighted best-match F1 of .91. They propose penalizing clustering precision for disagreement in the counts. Computing that penalty requires the reference count. Here we ask how tightly a different score, B-cubed, constrains that missing count.
\citet{draisbach2019} include agreement in cluster counts among the goals of duplicate detection and show how the choice of clustering procedure affects larger groups. \citet{nanayakkara2025} estimate pairwise errors from graph structure and similarities. \citet{christen2026} study how a given evaluation value can arise from different classification outcomes and assess which decision thresholds meet application-specific tolerances. We hold the output and scores fixed and vary the reference partition. Extremal questions about pairs of partitions have been asked in the other direction. \citet{chacon2023} fix the numbers of clusters on the two sides and find the smallest possible adjusted Rand index. We fix the index values and one partition, and find the extreme numbers of clusters on the other side.

\paragraph{Scoring partitions.}
\citet{bagga1998} introduced B-cubed. \citet{amigo2009} compare external measures on formal constraints. \citet{heusden2024} examine the effect of counting the record itself and distinguish ways of averaging F1. In author name disambiguation, the K-metric has the same precision and recall as B-cubed \citep{kim2019}, so our bounds apply to it unchanged. We retain the self-match, average precision and recall over records separately and take the harmonic mean of these two scores when reporting F1. \citet{menestrina2010} relate measures to the costs of splits and merges. We constrain their combined effects without assigning costs to the operations.

\paragraph{Counting and auditing.}
\citet{talburt2026} compare two outputs without a reference by counting which clusters were kept, merged, split or rearranged. \citet{johndrow2018} illustrate how accurate counts can coexist with poor linkage. \citet{heise2014} estimate cluster sizes from sampled records, \citet{chen2018} estimate unique entities from sampled pairs, and \citet{mathew2025} compare pipelines that estimate the entity count of a dataset without resolving all of it. \citet{sadinle2018} propagates linkage uncertainty into population estimation from multiple lists. Our target is the number of distinct entities represented in the file itself. With only a score report this is a problem of partial identification: the data confine the answer to a set and the task is to find that set \citep{manski2003}. With access to records we build on the entity evaluation framework of \citet{binette2023,binette2024}, the multiplicity principle \citep{sirken1970,wang2014} and bounded-mean tests \citep{waudby2024}. We can then compare the restrictions supplied by the scores with direct estimates from the same observations.

\section{The count compatible with a reported partition}\label{sec:main}
A file of $D$ records has $K$ reported clusters and $N$ true entities. Each is a partition of the same records. Include unmatched records as singleton clusters if they enter the count. Write $t_j$ for the size of reported cluster $j$, $u_i$ for the size of true entity $i$, and $s_{ji}$ for their intersection size. A positive intersection is a \emph{fragment}. Let $h_t$ be the number of reported clusters of size $t$, so $\sum h_t=K$ and $\sum t h_t=D$. The two record-weighted scores are
\begin{equation}\label{eq:scores}
 Q=\frac1D\sum_{j,i}\frac{s_{ji}^2}{t_j},
 \qquad R=\frac1D\sum_{j,i}\frac{s_{ji}^2}{u_i}.
\end{equation}
Precision is at least $K/D$, since $s^2\ge s$. Similarly $R\ge N/D$. Every finite instance has positive scores. Relabeling records maps any reported partition to any other with the same histogram. Thus in the absence of restrictions on which records may belong together, the histogram loses no information about the feasible counts.

\paragraph{The setting.}
Both partitions must cover the same records under the same singleton policy. An evaluator who holds the reference partition also holds the reference count, and should print it. Other readers hold the output and the scores and never see the reference. We write for them, and our experiments withhold the reference count until a decision has been made. A secret answer key creates such readers. While teams competed in the 2025 shared task on multilingual coreference, the gold test set stayed inside the scoring server, and B-cubed precision and recall were among the scores computed there \citep{novak2025}. (Those systems also choose which mentions to cluster, so our bounds would first need an agreed set of mentions. The server computed MUC and entity-based CEAF as well, and on an agreed set those give the count away, as Section~\ref{sec:weights} shows. The organizers later published the gold count.) Published reports leave counts out too. \citet{pavani2026} score six benchmarks and print each file's true number of entities, but not how many the system found. That is the mirror image of our case, and their scores are pairwise, so our bounds do not apply to it. A score measured on one file and carried over to another needs its own argument, and we leave that problem to Section~\ref{sec:open}.

\paragraph{The decision.}
Write $K$ for the reported count and $Y>0$ for a candidate true count. We use an inclusive tolerance $|K-Y|/Y\le .05$. For a count interval $[l,u]$, every candidate fails if $19l>20K$ or $21u<20K$. Every candidate complies if $21l\ge20K$ and $19u\le20K$. Otherwise we call the decision \emph{unresolved}. An unresolved interval certifies neither failure nor compliance. A wider outer bound may leave a decision open even when the exact integer possibilities would settle it.

\subsection{A first check from totals alone}\label{sec:base}
Let $F$ count fragments. If a reported cluster of size $t$ splits into $j$ fragments, its loss from perfect precision, in record units, satisfies
\[
 t-\sum_i s_i^2/t\ \ge\ t-\max_i s_i\ \ge\ j-1 .
\]
The last inequality holds because all other parts are positive. Sum over clusters and then apply the same argument to the true entities. Write $\Delta=D(1-Q)$ and $\Lambda=D(1-R)$. We obtain
\[
 0\le F-K\le\Delta,\qquad 0\le F-N\le\Lambda.
\]
Thus $K-\Lambda\le N\le K+\Delta$. We can also use $N\le DR$. At $Q=K/D$ every fragment is a singleton and the sum defining $DR$ counts entities exactly.

\paragraph{What sharp means.}
For each integer $m\ge1$, use $mD$ records and $mK$ clusters, preserving $Q,R$ exactly. Multiply each disclosed frequency by $m$. If a maximum size is disclosed, hold it fixed. Count the true entities and divide by $m$. The truth can change across copies, and entities can span copies. We call the closure of the union of all these normalized counts the \emph{replication interval}. A sharp endpoint is a limit in this experiment. Every count on one file lies inside the interval, but an integer in it need not occur on that file. We assume rational scores $K/D\le Q\le1$, $0<R\le1$ and unrestricted true sizes throughout this section.

\begin{theorem}[Only totals and scores]\label{thm:base}
With $D,K,Q,R$ alone, the replication interval is $\{DR\}$ if $Q=K/D$. Otherwise it is
\begin{equation}\label{eq:base}
 \left[\max\{0,K-D(1-R)\},\quad\min\{DR,K+D(1-Q)\}\right].
\end{equation}
\end{theorem}

The inequalities above prove necessity at every scale. We prove sharpness in Section~\ref{sec:coarse}. For the twelve records in Table~\ref{tab:opening}, the totals alone give $[2,8]$. Knowing that every reported cluster is a pair narrows the interval to $[5,7]$.

\paragraph{The additional information in one file.}
If $Q<1$, some reported cluster contains at least two fragments. Then $F-K\ge1$. Similarly $R<1$ implies $F-N\ge1$. Since these differences are integers, subtracting the two ranges gives
\begin{equation}\label{eq:single}
 K+\mathbf 1_{\{Q<1\}}-\lfloor\Lambda\rfloor
 \ \le N\le\
 K+\lfloor\Delta\rfloor-\mathbf 1_{\{R<1\}}.
\end{equation}
Intersect this with $[1,D]$ and any available count interval, rounding lower limits up and upper limits down. This calculation uses no cluster sizes. For instance, if $Q=1>R$ then $N\le K-1$ even when the right endpoint of~\eqref{eq:base} is $K$. The improvement of one entity need not persist after division by $m$.

\paragraph{A point estimate.}
The same two inequalities give an estimate if we keep their slack. For a reported cluster of size $t$ in $j$ fragments the slack is $t-\sum_i s_i^2/t-(j-1)\ge0$. Let $\sigma_Q$ be its sum over reported clusters and $\sigma_R$ the corresponding sum over true entities. Then $F-K=\Delta-\sigma_Q$ and $F-N=\Lambda-\sigma_R$, so
\begin{equation}\label{eq:guess}
 N=K+D(R-Q)+\sigma_R-\sigma_Q .
\end{equation}
The slack of a cluster or an entity is zero when it is intact, when it consists of singleton fragments, and always when it has at most two records. If no group on either side exceeds two, $K+D(R-Q)$ is the count. With small groups it should be close. With large ones it can be far off, and nothing in the report bounds the error except the intervals below. For Table~\ref{tab:opening} it gives 5 under both truths, which is right for one of them.

\subsection{Representing precision, recall and the count together}
This is the marking argument promised in the introduction. Imagine choosing one record uniformly within each true entity and marking its fragment. An entity of size $u$ contributes exactly one mark. A fragment of size $s$ receives it with probability $s/u$, so its expected marked mass is $s^2/u$. Adding this expectation over fragments gives $DR$. The number of marks gives $N$. This is a device for representing a possible truth, and requires no sampling by the report recipient.

For one reported cluster of size $t$, partition $t$ into positive integers $s_1,\ldots,s_l$ and mark any subset of them. A \emph{row} records three numbers
\begin{equation}\label{eq:row}
 x=\sum_{\rm marked}s_i,\qquad e=\frac1t\sum_{i=1}^l s_i(s_i-1),
 \qquad y=\#\{\text{marked parts}\}.
\end{equation}
The cluster contributes $1+e$ to $DQ$, and we call $e$ its \emph{excess}. For a split $2+1$, marking only the pair gives $(x,e,y)=(2,2/3,1)$. Marking only the singleton gives $(1,2/3,1)$. Different copies of a cluster size can use different rows. Their weights represent frequencies per original file.

\begin{lemma}[Marking fragments]\label{lem:mark}
Take nonnegative weights on rows with total weight $h_t$ at each $t$. Denote sums over all rows, with those weights, by $\langle\cdot\rangle$. For rational $Q,R$ with $K/D\le Q\le1$ and $0<R\le1$, the replication interval equals the set of $\langle y\rangle$ satisfying
\begin{equation}\label{eq:constraints}
  \langle x\rangle=X=DR,\qquad \langle e\rangle=E=DQ-K.
\end{equation}
\end{lemma}

\begin{proof}
\emph{Every file gives feasible weights.} In a real partition, random marking as above gives one mark per entity and expected mass $s^2/u_i$ in each fragment. Expected row counts therefore satisfy~\eqref{eq:constraints}. Scaling back from any number of copies preserves the equations.

\emph{Feasible weights give files.} Conversely, first take rational weights. Marked fragments can be made separate entities. The difficulty is disposing of all remaining fragments without changing the scores. Choose an integer $g>1/R$ and keep the original marks on a fraction
\[
 \lambda=\frac{R-1/g}{R(1-1/g)}
\]
of each row type. The choice of $\lambda$ compensates for the positive recall of the unmarked fragments in a finite construction. Erase all marks on its other copies, leaving fragment sizes unchanged. Clear denominators, then replicate every resulting row $g$ times. For each unmarked position make one entity of its $g$ corresponding fragments. Distinct positions always use distinct entities. Thus no two fragments of one cluster coalesce. A fragment of size $s$ contributes $s$ to the recall numerator when marked and $s/g$ otherwise. The resulting recall is $\lambda R+(1-\lambda R)/g=R$ exactly. Precision has not changed. Writing $F=\langle l\rangle$ and $Y=\langle y\rangle$, the true count per original file is
\[
 \lambda Y+(F-\lambda Y)/g=Y+(F-Y/R)/g,
\]
which tends to $Y$ as $g$ grows. \emph{Closing the set.} The feasible weights form a compact rational polytope. Rational points are dense in it, and its projection onto $Y$ is closed and convex. It is nonempty because fully split and intact rows permit any mean $E$ between 0 and $D-K$, and marking all or none independently gives any $X$ between 0 and $D$.
\end{proof}

\subsection{Computing the two endpoints}
For integer $t$ define a list $\mathcal C_t$ by the following rules. Repetitions can be dropped.
\begin{enumerate}
\item Leave all parts unmarked, using either $t$ singletons or one intact part.
\item For each $k=1,\ldots,t$, mark $\lfloor t/k\rfloor$ parts of size $k$. Leave the remaining records as unmarked singletons.
\item For each $j=1,\ldots,t$, divide $t$ as evenly as possible into $j$ marked parts. Their sizes differ by at most one.
\end{enumerate}
Let $B_h(X)$ be the maximum of $\sum_t x_t/t$ with $0\le x_t\le t h_t$ and $\sum x_t=X$. Fill the smallest sizes first, allowing part of the last size. Set $\Delta=D(1-Q)=D-K-E$.

\begin{theorem}[Sharp endpoints for arbitrary reported sizes]\label{thm:main}
Under Lemma~\ref{lem:mark}, the lower and upper endpoints are
\begin{align}
 N_-&=\min\{\langle y\rangle:\ \langle x\rangle=X,\
               \langle e\rangle\le E,\ \text{rows from }\mathcal C_t\},\label{eq:lower}\\
 N_+&=\min\{X,\ B_h(X)+\Delta\}.\label{eq:upper}
\end{align}
The weights are nonnegative and sum to $h_t$ at each size. In fact the lists $\mathcal C_t$ preserve the entire row convex hull, so equality in the excess constraint also works. There are at most $2t+2$ rows per observed size and at most $2D+2K$ in total.
\end{theorem}

\begin{proof}
\emph{Upper endpoint.} In any row, $y\le x$. Also
\[
 y-x/t=\sum_{\rm marked}(1-s_i/t)
 \le\sum_i s_i(1-s_i/t)=t-1-e.
\]
Summation gives both upper bounds. To achieve them, start with intact rows and mark a mass $X$ by filling the smallest sizes first. This yields $B_h(X)$ marks. Break marked rows into marked singleton parts, using fractions of rows if necessary. Each broken row adds $t-1$ marks and consumes $t-1$ units of precision loss. The available gain is $X-B_h(X)$. Spend any remaining loss on unmarked rows, which bring the total capacity to $D-K$. These four kinds of rows all occur in the lists.

\emph{Lower endpoint.} First allow excess at or below the target. For fixed integers $x,y$ make every unmarked record a singleton. Balance the $y$ marked parts, since transferring a record from a larger to a smaller part when their sizes differ by at least two decreases the sum of squares. This minimizes $e$ without changing $x,y$. When $y=0$ this gives the unmarked singleton row.

For fixed $y\ge1$ the minimized $te$ is piecewise linear in integer $x$ after interpolation. On $ky\le x\le\min\{(k+1)y,t\}$ it is $2kx-k(k+1)y$. The entire triple $(x,te,y)$ varies affinely on this segment, so interpolation of the two endpoint rows gives every intervening triple. At $x=t$ these are the balanced rows of rule 3. At $x=ky$ the triple $(x,te,y)=y(k,k(k-1),1)$ lies on the segment between zero and the rule 2 row with $\lfloor t/k\rfloor$ marks. Thus all the required minima come from the short lists.

\emph{Restoring equality.} For each size, replace its mixture by intact rows marked all or none in the proportion preserving its marked mass. Excess rises to its maximum, and the new mark count equals the marked mass divided by $t$, no greater than before. Interpolating the original and replacement mixtures restores any target excess between the two. Hence allowing $\langle e\rangle\le E$ did not lower the optimum. This argument and the upper construction also apply to a single size at prescribed mean $x,e$. They recover both ends of every vertical slice of its row hull, and mixing recovers the slice. Finally $\sum_{t:h_t>0}t\le D$ and the number of observed sizes is at most $K$, giving the stated column bound.
\end{proof}

\paragraph{A checkable certificate.}
The dual of~\eqref{eq:lower} has only two global prices after eliminating the per-size constants. Write
\begin{equation}\label{eq:dual}
 c_t(a,b)=\min_{\mathcal C_t}(y-ax-be),\quad
 N_-=\max_{a\in\mathbb R,\ b\le0}
 \left\{aX+bE+\sum_t h_t c_t(a,b)\right\}.
\end{equation}
Any such prices yield a lower bound by summing the row inequalities. Equality follows by finite linear programming duality. A proposed price pair and a feasible list of weights with the same value certify the optimum without trusting numerical tolerances. There is a basic optimum with at most two more positive weights than there are sizes.

\paragraph{The six pairs.}
For Table~\ref{tab:opening}, $X=8$, $E=3$ and $\Delta=3$. The four distinct rows of $\mathcal C_2$ in $(x,e,y)$ order are
\[
 (0,0,0),\qquad(0,1,0),\qquad(2,0,2),\qquad(2,1,1).
\]
All satisfy $y\ge x-e$, so $N_-\ge8-3=5$. Also $N_+\le8/2+3=7$. The two displayed truths attain the endpoints on the original file.

\paragraph{A certificate without a linear program.}
A reader with a calculator can skip the linear program. The inequality for pairs suggests trying $(a,b)=(1,-1)$ for every size. This gives
\begin{equation}\label{eq:quick}
 N\ \ge\ K+D(R-Q)+\sum_t h_t c_t(1,-1).
\end{equation}
For a fixed partition of $t$, marking a part of size $s$ changes $y-x+e$ by $1-s\le0$, so all parts may be marked. Among $j$ marked parts the most even split minimizes $e$. Consequently one can compute the price by scanning $j=1,\ldots,t$. With $q_j=\lfloor t/j\rfloor$ and $r_j=t-jq_j$,
\[
 c_t(1,-1)=\min_{1\le j\le t}
 \left[j-t+\frac{j q_j(q_j-1)+2q_j r_j}{t}\right].
\]
Use the larger of this count bound and the lower bound from totals. The sorted sum in~\eqref{eq:upper} still gives the exact upper endpoint. This shortcut can leave an undercount unresolved when optimizing the prices would certify it.

\paragraph{Reversing the question.}
If the true size distribution is given and the unknown is the number of reported clusters, exchange the partitions in~\eqref{eq:scores}. The histogram then describes the entities, $X=DQ$, $E=DR-N$, and Theorem~\ref{thm:main} bounds $K$. This use of the theorem requires a different input.

\subsection{How much does the histogram add?}\label{sec:coarse}

\begin{proof}[Proof of sharpness in Theorem~\ref{thm:base}]

\emph{Minimum precision.} At minimum precision the row constraints force singleton fragments and hence $y=x$ in each row. \emph{Upper endpoint.} For $Q>K/D$ take sizes 1 and $T$, with $h_T=(D-K)/(T-1)$ and $h_1=K-h_T$. Take $T$ large enough that both are nonnegative, and clear denominators by replication. Then $B_h(X)$ tends to $\min(X,K)$, giving the upper endpoint. \emph{Lower endpoint.} For the lower endpoint allocate as much of $X$ as possible to size $T$. Divide each large row into parts of size at most $\lceil\sqrt T\rceil$, filling them to that size except possibly the last. Mark all parts of a suitable fraction of these rows and use singleton rows for the remaining mass. The large rows contribute $O(T^{-1/2})$ to both total marks and excess at the original scale. Since $E>0$, this is feasible for~\eqref{eq:lower} for large $T$. The required singleton marks tend to $\max(0,X-D+K)$. Both constructions use the same histogram, so intermediate values follow as well.
\end{proof}

The largest reported size blocks the limiting construction with $T\to\infty$, and that is why disclosing it helps. The next theorem is the one we would hand to a practitioner. Most reports will never contain a full histogram. They don't need to. Whatever sizes were left out, the worst case puts all the missing clusters at the two ends, as singletons and as clusters of the largest size.

\begin{theorem}[Partial disclosure]\label{thm:partial}
Suppose the largest reported size $M$ is given. Fix in advance any set of sizes strictly between 1 and $M$ and disclose their frequencies. Subtract these clusters and their records from $K,D$, leaving $k,d$. For feasible data with $M>1$, keep the disclosed frequencies and complete the rest by
\begin{equation}\label{eq:max}
 h_M^*=(d-k)/(M-1),\qquad h_1^*=k-h_M^*,
 \qquad h_t^*=0\quad\text{for all other free sizes}.
\end{equation}
Theorem~\ref{thm:main} on $h^*$ gives the entire replication interval when only the specified information is fixed. The counts of singletons and largest clusters are undisclosed. Released frequencies and totals scale together, with $M,Q,R$ fixed and no cap on true sizes. If $M=1$ the histogram is known.
\end{theorem}
\begin{proof}
\emph{Upper endpoint.} The two counts in~\eqref{eq:max} are nonnegative, with $h_M^*>0$ since a maximum occurs. Replication clears the frequency denominators. This realizes the histogram, while count endpoints may still require limits. For marked mass $z$ on the undisclosed rows, their contribution to $B_h$ is at most $\min\{z,k-(d-z)/M\}$, by bounding the marked and unmarked contributions separately. Filling the new singletons first attains this for every $z$, proving the upper claim.

\emph{Lower endpoint, one size at a time.} For the lower claim use the full rows and the excess inequality in~\eqref{eq:lower}. Take $t$ copies of an undisclosed row of size $1<t<M$, with $x$ marked records, $y$ marks and $S=\sum_i s_i(s_i-1)$ per copy. Dismantle one copy. Use one record to form a separate singleton, marked exactly when $x=t$. Add one record to each remaining copy as follows. In $x-y$ copies enlarge a smallest marked part, of size $s_0$. In $y-\mathbf{1}_{x=t}$ other copies add a marked singleton. All other additions are unmarked singletons. These instructions use at most $t-1$ copies and preserve total marked mass and marks. Since $s_0(x-y)\le S$, the new total excess is
\[
 \frac{(t-1)S+2s_0(x-y)}{t+1}\le S,
\]
the old total being $S$. With no marks take the second term to be zero.

\emph{Repeating the step.} Scale this operation to fractional weights and repeat until the free rows have sizes 1 and $M$ only. Tag each originally disclosed row and never alter it. At size $t$ transform only untagged rows, even if $t$ is a disclosed size. Each step creates singletons and rows of size $t+1$, so processing in increasing order leaves exactly the tagged rows at every interior size. The two remaining frequencies are forced by $k,d$. By the equality restoration in Theorem~\ref{thm:main}, exact excess can be restored without increasing the mark count. Thus the same admissible completion realizes both bounds in the closure, and its convex row hull supplies all intermediate values.
\end{proof}

The theorem includes disclosure of $M$ alone. At fixed prices in~\eqref{eq:dual}, revealing an additional size $t$ improves the lower certificate by $h_t[c_t-((M-t)c_1+(t-1)c_M)/(M-1)]$. This is nonnegative by the same operation and $b\le0$. Reoptimizing can change both prices. Choosing the indices after seeing a file can itself convey information.

\paragraph{Rounding.}
A reported pair that denotes a rectangle of possible scores can be handled by two corners. The lower endpoint is nondecreasing in $R$ (erase marks) and nonincreasing in $Q$ (relax the excess budget). The upper endpoint is nondecreasing in $R$ and nonincreasing in $Q$ by~\eqref{eq:upper}. Take the lower bound at the largest $Q$ and smallest $R$, the upper bound at the opposite corner, after intersecting with $Q\in[K/D,1]$ and $R\in(0,1]$. At an open end use a one-sided limit. Apply~\eqref{eq:single} only with conditions valid throughout the cell. In particular, a printed 1.000 need not mean a perfect score. An empty intersection signals inconsistent inputs. This calculation addresses numerical precision only.

\subsection{Checking the catalog report}\label{sec:cddb}
Return to the opening question with $D=9{,}763$, $K=8{,}772$, $M=46$. The printed scores .923 and .999 give $Q\le .9235$ and $R\ge .9985$ under rounding to the nearest thousandth. A reader needs a lower bound greater than $20K/19\simeq9{,}233.68$ to certify an undercount exceeding 5\%. With only the maximum and these scores the lower endpoint is about 8,820.18.

Suppose the reader can obtain $(h_2,\ldots,h_7)=(386,87,15,12,17,9)$. The residual totals give $h^*_{46}=199/45$ and $h^*_1=370871/45$ by~\eqref{eq:max}. For sizes $1,2,3,4,5,6,7,46$ the prices $c_t(1,-1)$ are respectively
\[
 0,\quad 0,\quad -1/3,\quad -1,\quad -7/5,\quad -2,\quad -18/7,\quad -768/23.
\]
The weighted sum is $-128288/483$. Substitution in~\eqref{eq:quick} at the adverse corner gives
\[
 N\ge 8{,}772+9{,}763(.9985-.9235)-128288/483
   =178490107/19320>9{,}238.
\]
The conclusion follows from the report alone. No reference partition was consulted, no model was fitted and nothing was sampled. The catalog undercounts its discs by more than 5\%, and a reader can prove it by hand.

\begin{figure}[h!]
\centering\input{figures/cddb.tex}
\caption{CDDB with center clustering at two similarity thresholds. Each segment gives $100(1-K/Y)$ over the closed count interval at exact scores. Totals uses the scores and counts $D,K$. Max adds $M$, Short adds sizes 2 through 10 below $M$, and Full uses the entire histogram. A segment wholly to the right of 5 certifies excessive undercount. The dots use the reference count.}\label{fig:cddb}
\Description{At threshold .45, the lower end crosses five percent after adding the short list. At .50 even the full histogram spans the boundary. Both observed errors exceed five percent.}
\end{figure}
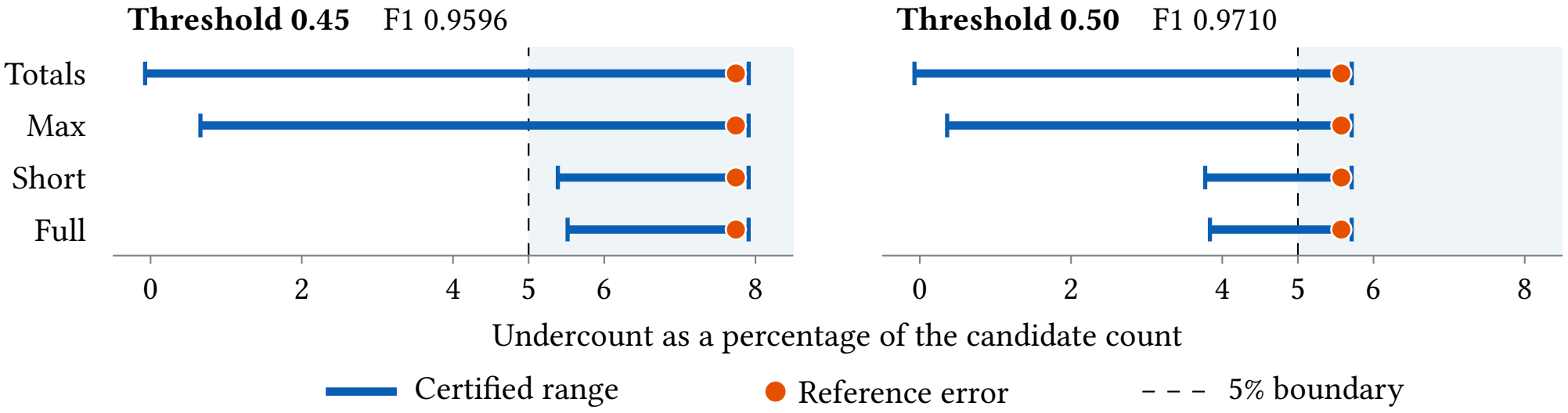

Figure~\ref{fig:cddb} gives the comparison with exact scores. At threshold .45 the full histogram gives a lower endpoint of 9,284.04. At threshold .50, $K$ increases to 8,978 and F1 rises from .9596 to .9710. The replication interval with the full histogram $[9{,}336.18,9{,}521.82]$ now straddles the new boundary $20K/19\simeq9{,}450.53$. Only at this point do we use the reference count of 9,508. The two undercounts are 7.74\% and 5.57\%. The second is a real failure that the interval leaves unresolved. Better matching made the error smaller and, in doing so, made it impossible to prove. This is literal. The same output and exact scores fit a truth with 9,450 entities, which is within the tolerance, and another with 9,451, which is outside it. The package builds both.

\section{Which counts occur on one file?}\label{sec:finite}
A fixed histogram can rule out equality even before applying~\eqref{eq:single}. For $Q=1>R$, the unmarked mass is $D-X>0$. Thus for every allocation,
\[
 K-\sum_t x_t/t=\sum_t(t h_t-x_t)/t\ge (D-X)/M>0.
\]
It follows that $N_+=B_h(X)<K$. A different issue is whether the bound itself can be attained.

Consider three reported singletons and one pair. Join the three singletons into one true entity and leave the pair intact. Then $D=5$, $K=4$, $Q=1$, $R=3/5$ and $N=2$. Theorem~\ref{thm:main} gives $[2,3]$. The upper endpoint allocates all marked mass to singletons. After any finite replication by $m$, each pair remains intact by precision one and has positive probability of receiving a mark. A marked pair costs two units of mass for one mark. Thus expected marks are strictly fewer than the expected marked mass $3m$, and the normalized count never reaches three.

\begin{proposition}[Attainment and approximation]\label{prop:finite}
A rational point at fixed scores and histogram is realized after some replication if and only if it has a rational representation in the full row system in which, for each partition shape used before marking, each position is marked with positive total weight. Here a shape records the ordered sizes before marks are applied. Moreover, with $M=\max\{t:h_t>0\}$ and $H_M=\sum_{j=1}^M1/j$, each endpoint $Y$ has a realization on the original histogram with count $N'$ and scores $Q',R'$ satisfying
\[
 |N'-Y|\le3M,\qquad D|Q'-Q|\le2M,\qquad
 D|R'-R|\le 2M+M H_M.
\]
The approximation allows score error. It does not give attainment at the exact original scores.
\end{proposition}
\begin{proof}
\emph{Attainment.} Necessity follows by random marking. For sufficiency clear denominators. If a shape now has $n$ copies and a position of size $s$ has total mark weight $a$, then $1\le a\le n$. Partition those $n$ copies into $a$ nonempty groups for that position. Each group makes one new entity whose contribution to $DR$ is $s$, regardless of group size. Use separate entities for each position. This preserves both scores and the count.

\emph{Approximation.} For the approximation take a basic endpoint solution with both score constraints equalities. Floor its weights and fill the missing rows with arbitrary rows of the same sizes. The number missing is an integer at most two, since each size accounts for at most one less than its number of positive weights. The change in each total $x,e,y$ is at most $2M$. Give each mark a separate entity. In each row rank the unmarked fragments by decreasing size, then make one entity per rank across rows. This adds at most $M$ entities. The recall numerator contributed by rank $j$ is a weighted average of fragment sizes, at most $M/j$. This proves the claims.
\end{proof}

The error terms can be large if one cluster contains most of the records. They are small relative to $D$ for bounded $M$ as the file grows. To test a tolerance on a single file we use the necessary inequalities, without assuming that every enclosed integer occurs.

\input{finite}

\section{Evaluation on six benchmark files}\label{sec:data}
We now ask how often the bounds deliver. We took six public files with known answers, ran every setting of a fixed grid of matching methods, hid the reference count, and asked each level of disclosure for a verdict.

\subsection{Methods}

\paragraph{Reference partitions.}
We used the pyJedAI versions of Cora citations, CDDB music discs, Abt-Buy product listings and Restaurant listings \citep{pyjedai,mccallum2000,kopcke2010,tejada2001}, and the Splink versions of Febrl 3 and Historical people \citep{splinkdata,febrl2008,splink2022}. Febrl is synthetic and the historical file includes simulated corruption. Connected components of reference pairs define entities in the first four files, with unpaired records treated as singletons. Twelve of the 1,097 Abt-Buy reference pairs named an absent record and were excluded. The other two files use their supplied group labels. Results are relative to these reference conventions. Our Cora file has 1,295 records, where \citet{nanayakkara2025} use 1,875.

\paragraph{Generating errors.}
We joined text fields after removing record keys and reference labels, lowercased them, normalized whitespace, and took cosine similarity of word-boundary character trigrams weighted by sublinear term frequency and inverse document frequency. The Febrl features include a noisy synthetic Social Security identifier. For Historical people we used full name, birth date and place, simulated postcode, gender and occupation. We stored term weights as multiples of $2^{-45}$ and similarities as multiples of $2^{-40}$, so that ties are exact and the links do not depend on the computer. For each threshold from 0.30 to 0.90 in steps of 0.05, we retained edges at or above threshold. We applied connected components, two center-based procedures \citep{hassanzadeh2009,draisbach2019}, and random pivot clustering \citep{ailon2008} with seed 23.

Both center procedures process edges by decreasing similarity, breaking ties lexicographically by the two record indices, smaller index first. Two free records form a center and a member, with the first record the center. An existing center accepts a free neighbor. In the merge version, a center encountering an assigned noncenter also joins their groups. Other edges do nothing. The pivot procedure takes each still-free record in a random order with all its still-free neighbors. These definitions specify our implementations. We used one pivot order per file throughout. The 52 settings per file form a fixed comparison grid. We relabeled each output by order of first occurrence in the input records and compared the resulting assignment vectors within file. The 312 settings gave 297 distinct file-partition pairs. Restaurant alone had 39 distinct outputs in 52 settings. Even after removing repeats, thresholds and methods share records.

\paragraph{Information released.}
We computed exact rational $Q,R$ from the intersections with the reference partition. The input to the count calculation was $D,K,Q,R$ and the specified cluster sizes. We used four levels of information throughout. \emph{Totals} gives no sizes. \emph{Max} adds $M$. \emph{Short} adds $h_t$ for every $2\le t\le10$ with $t<M$, including zero frequencies. \emph{Full} gives the entire histogram. The partial releases use Theorem~\ref{thm:partial}. We fixed the Short rule for the comparison and report it descriptively on these files. For three-decimal reports we rounded halves up and used closed cells of radius .0005 clipped to the score range.

\paragraph{Numerical checks.}
We rebuilt all partitions from the pinned inputs. A small simplex solver proposes a basis and finishes in rational arithmetic, so every reported bound is an exact fraction. Rational primal weights and dual prices verified the lower optima and a separate dual formula checked the sorted upper sums. We checked 2,184 endpoint pairs including rounded scores, partial releases and reversal of the partitions. Enumeration checked the row hull through size 10 and the intervals on 15,847 cases through seven records. For the full histogram, dynamic programming over all marked partitions confirmed the prices of every reported size up to 60, which covers all clusters in 226 settings. A separate program rebuilds Tables~\ref{tab:signs} and~\ref{tab:tolerance} from the fragment patterns.
\subsection{Which errors can the report detect?}

A high score is weak evidence of a good count. In Table~\ref{tab:signs}, 46 of the 128 settings with F1 of at least .90 fail the 5\% tolerance, including all 19 between .90 and .95. Short proves 23 of those 46 wrong and Full proves 24. Repeated outputs do not drive this. Counting each distinct output once, 37 of 113 fail. The 128 settings come from three files, CDDB (46 settings, 15 failures), Restaurant (43 and 20) and Febrl 3 (39 and 11). The failures also depend on the threshold. In each of the twelve method sweeps on those three files, the setting with the highest F1 has a count within 1.5\%. That took the reference partition to find, and it does not carry over to the matchers of Section~\ref{sec:current}.

\begin{table}[h!]
\caption{Failures of the 5\% tolerance. The column labeled Actual gives the number of failures under the reference partition. The four columns at right count failures certified by closed replication intervals with exact scores. Each file contributes 52 settings. The last panel regroups the 226 failing settings by their actual error.}\label{tab:signs}
\centering\small
\setlength{\tabcolsep}{5.5pt}
\begin{tabular}{lrrrrrr}\toprule
& & &\multicolumn{4}{c}{Certified failures}\\
\cmidrule(lr){4-7}
Band & Settings & Actual & Totals & Max & Short & Full\\\midrule
\tabinput{tables/strata.tex}\bottomrule
\end{tabular}
\end{table}

The scores did give away the direction. In all 46 of these failures the lower score named the error: precision below recall meant an undercount, and recall below precision an overcount. Over the whole grid this held in 219 of the 226 failures. It is a pattern in these files and no theorem, since the two truths in Table~\ref{tab:opening} share one score pair and err in opposite directions.

\paragraph{A rough guess.}
The estimate $K+D(R-Q)$ from~\eqref{eq:guess} is within 5\% of the truth in 119 of the 128 high-scoring settings, where $K$ itself is in 82. It repairs 39 of the 46 failures. The files differ sharply. Over all thresholds it succeeds in all 52 settings on CDDB, 49 on Restaurant, 32 on Abt-Buy and 30 on Febrl 3, and in none on Cora or Historical people, whose entities are large. It also depends on the matcher. For the trained classifier of Section~\ref{sec:current} it gains little or nothing over $K$. We would use it as a hint on files of small groups. It proves nothing, and the bounds still have to give the verdict.

\paragraph{What each number buys.}
Of the 226 reported counts outside tolerance, Totals detected 71 and Max detected 101 (Table~\ref{tab:signs}). Totals can never prove an undercount, because its lower endpoint does not exceed $K$. Of the 70 failures that Short adds to it, 41 are undercounts. Short recovered 40 of the 48 further failures detectable with Full, although it reproduced both Full endpoints in only 140 settings. With three-decimal scores Max, Short and Full detected 99, 141 and 147.

\paragraph{Other tolerances.}
Nothing here hinges on 5\%. Table~\ref{tab:tolerance} repeats the count at tolerances from 1\% to 20\%. At every one of them Short proves at least 94\% as many failures as Full.

\begin{table}[h!]
\caption{The same comparison at five tolerances, over all 312 settings. The column labeled Actual counts reported totals whose relative error exceeds the tolerance. The other columns count those that each level of disclosure proves wrong at exact scores.}\label{tab:tolerance}
\centering\small
\begin{tabular}{lrrrrr}\toprule
Tolerance & Actual & Totals & Max & Short & Full\\\midrule
\tabinput{tables/tolerance.tex}\bottomrule
\end{tabular}
\end{table}

\paragraph{Distance from the boundary.}
Full detected 121 failures with error above 25\%, but only five of 28 with error over 5\% and at most 10\%. All five also survived Short and three-decimal reporting. At F1 of at least .95, Full detected only eight of 27 failures. A reader who sees a high F1 or an unresolved interval should not take either one as a passing grade.

\paragraph{How much does optimizing the lower bound buy?}
Very little. Using~\eqref{eq:quick} with the totals check and the sorted upper endpoint detected 97, 139 and 147 failures with Max, Short and Full. The package includes this calculator version.

\begin{figure}[h!]
\centering\input{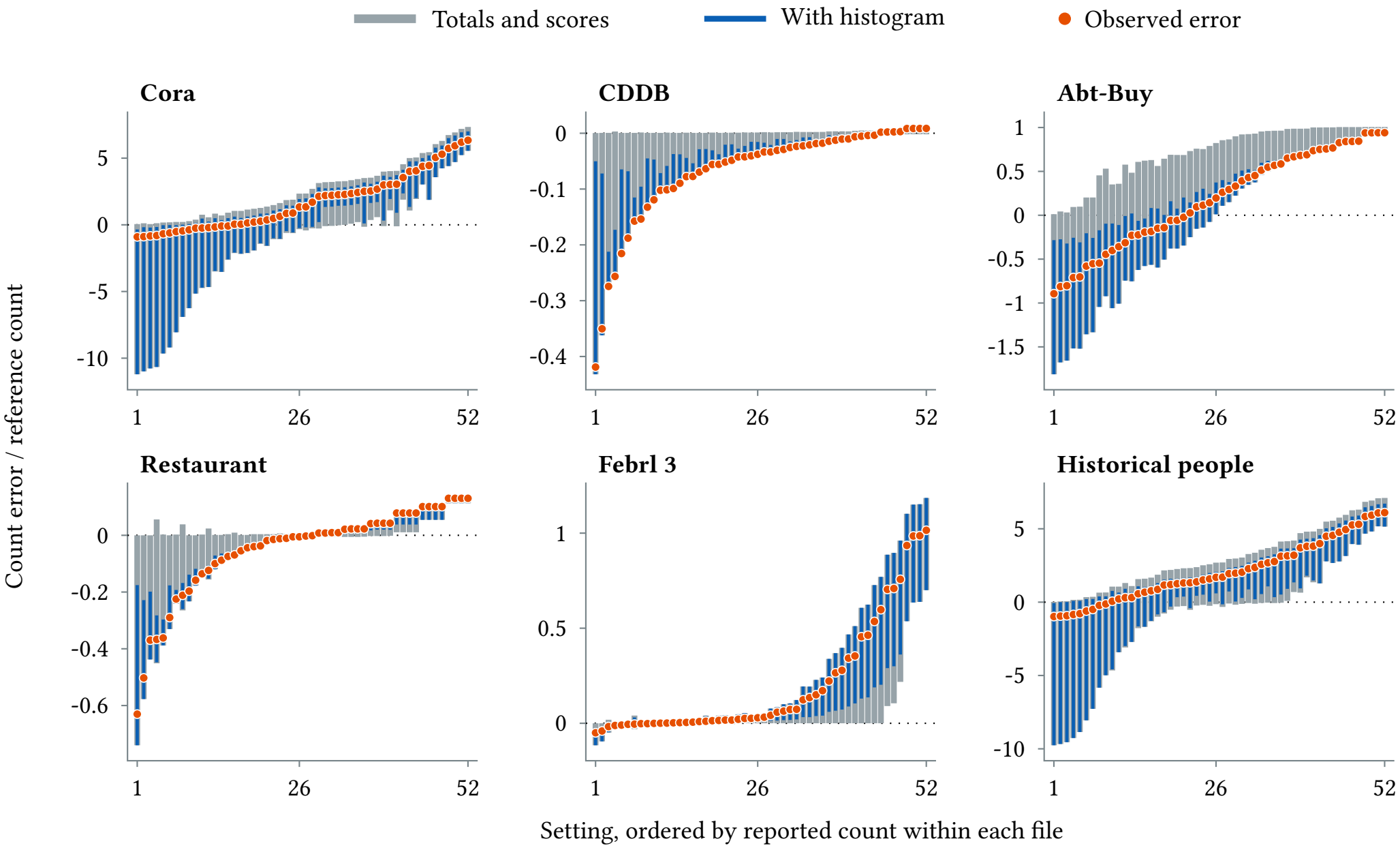}
\caption{Possible errors in the reported count before and after disclosing the output histogram. For a candidate count $Y$, the ordinate is $(K-Y)/N_{\rm ref}$. The reference denominator gives a common plotting scale. The decision itself uses the candidate denominator $Y$. The dots show $(K-N_{\rm ref})/N_{\rm ref}$. Each panel has its own vertical scale.}\label{fig:intervals}
\Description{Six panels order settings by their reported count. Dark intervals after disclosure lie within light intervals. The intervals often exclude zero on CDDB, Restaurant and Febrl. They remain broad in parts of Cora and Historical people.}
\end{figure}

\paragraph{Certifying accuracy and direction.}
The median reduction in interval width from Totals to Full was 33.2\% (Figure~\ref{fig:intervals}). All four closed intervals certified the same 75 of 86 compliant counts, and Full left 88 decisions open. Direction is easier to prove than failure. The four levels excluded $K$ in 78, 197, 237 and 248 settings, and intersecting with~\eqref{eq:single} raises the first number to 120. The single-file arguments of~\eqref{eq:single} and Section~\ref{sec:finite} settled two more settings under Full, for a final tally of 150 outside, 76 within and 86 unresolved.

\begin{table}[h!]
\caption{Highest B-cubed F1 in each file's 52 settings. $K$ is the reported count and $N$ the reference count. Bounds use the exact scores and reported size frequencies. Display values are rounded.}\label{tab:winners}
\centering\footnotesize\setlength{\tabcolsep}{3.3pt}
\begin{tabular}{lrrrrrrrr}\toprule
File & $D$ & $K$ & $N$ & $Q$ & $R$ & F1 & $N_-$ & $N_+$\\\midrule
\tabinput{tables/winners.tex}\bottomrule
\end{tabular}
\end{table}

\paragraph{Selecting one setting per file.}
Table~\ref{tab:winners} uses the reference labels to select the highest F1, breaking ties by grid order. Full certifies all three compliant winners and only one of the three failures, Abt-Buy. It leaves even the direction open on Cora (153 reported works for 112) and Historical people (9,144 for 5,156). On Febrl 3 the interval contains one whole number, 2,000, so the report gives the count away. A large cluster can contain many fragments while leaving their grouping into entities uncertain.

One check lies outside the grid. On Abt-Buy, mutual nearest neighbors across stores using title trigrams gave F1 .942 at threshold .30, compared with .658 for the best grid setting. The 1,266 clusters still overcount 1,076 entities by 17.7\%. That makes a fourth file with a high F1 and a bad count, and Max is enough to prove it wrong.

\subsection{Current matchers}\label{sec:current}
Trigram cosine is an old way to compare records, and a reader can fairly ask whether the gap survives a modern one. We ran two. The first is a pretrained text embedding, BGE-base, with no training of ours \citep{xiao2024}. The second follows the basic recipe of Ditto \citep{li2020}. Two records are written out as text, and a language model is fine-tuned to say whether they match. Ours is a six-layer MiniLM already trained to rank passages \citep{wang2020}, and we fine-tuned one for each file.

We split the entities of each file at random, 40\% for training, 20\% for validation and 40\% for test, and treated each part as a file of its own. Candidate pairs join each record to its $k$ nearest others by trigrams and by embedding, where $k$ is ten or the size of the largest training entity, whichever is larger. The classifier saw at most 4,000 matching pairs and three nonmatching candidates for each. We kept the epoch with the best average precision on validation pairs, out of at most five. The four clustering procedures then ran at thirteen thresholds, .60 to .96 for the embedding and the grid above for the other two. We fixed this design in writing before computing any score. The main run uses one split and one training run per file. We then repeated it on new splits, reported at the end of the section.

\begin{table}[h!]
\caption{Test entities only, settings with F1 of at least .90. Each matcher has 312 settings on the six files. Fail and Comply refer to the 5\% tolerance, and the columns after them count the verdicts that Short and Full prove. For the last two columns, each file and procedure uses the threshold with the best validation F1.}\label{tab:matchers}
\centering\small
\begin{tabular}{lrrrrrrrr}\toprule
& & \multicolumn{3}{c}{Fail} & \multicolumn{2}{c}{Comply} & \multicolumn{2}{c}{Threshold chosen}\\
\cmidrule(lr){3-5}\cmidrule(lr){6-7}\cmidrule(lr){8-9}
Matcher & Settings & Actual & Short & Full & Actual & Short & Settings & Fail\\\midrule
\tabinput{tables/matchers.tex}\bottomrule
\end{tabular}
\end{table}

The gap survives (Table~\ref{tab:matchers}). With the two current matchers, 61 of the 240 settings at F1 of at least .90 miss the count by more than 5\%. Short proves 28 of them wrong and Full 29. The classifier fails least often, in 34 of 178. In all 61 the lower score again names the direction. The estimate $K+D(R-Q)$ helps the embedding, where it is within 5\% in 54 of 62 settings against 35 for $K$. It gives the classifier nothing, with 140 of 178 against 144.

\paragraph{Thresholds chosen on labeled data.}
A careful team would tune the threshold on labeled pairs. We did the same with the validation entities. Of the 48 outputs chosen this way for the two current matchers, 31 reach .90 on the test entities, and six of the 31 still miss. Two are on Febrl 3. Four are on Cora, whose test part has only 45 entities, so three miscounted works are enough to break the tolerance. One of these is the classifier with merge-center, which reports 40 works for 45 at an F1 of .961. No level of disclosure proves any of the six. The same reports do prove 20 of the 25 good counts right. A verdict left open is a reason to audit.

These last counts are fragile, and we checked them after seeing the results. In 18 of 24 cases the threshold chosen for the classifier sat at an edge of its grid. With the grid extended to .999, four of 19 chosen outputs at .90 or above still missed. We also trained again. Restaurant supplied only 44 matching pairs for training, and the first run had no failure among its four chosen outputs there. We retrained on the same split. All four chosen outputs reached .90 again and all four undercounted by more than 5\%. Short proved every one of them wrong.

\paragraph{New splits.}
One split could mislead, so we drew new ones, with their number and the counts to report fixed in writing first. We left out Historical people, because no current matcher reached .90 on it in the main run. The embedding ran on 20 new splits, and wrong counts turned up on every one. Between 38\% and 52\% of its settings at F1 of at least .90 missed the count by more than 5\%, 559 of 1,250 in total, and Short proved 217 wrong. The classifier was trained again on two new splits and missed in 81 of 365, with 36 proven. Tuned thresholds did not rescue either matcher. On every split at least one chosen output at .90 or above missed, 63 of 273 for the embedding and three of 29 for the classifier. No level of disclosure proved any of those 66, while Short proved 184 of the 236 good counts right. The lower score named the direction in 546 of the 559 embedding failures and in all 81 of the classifier. The estimate again helped the embedding, 1,039 settings within 5\% against 691 for $K$, and barely moved the classifier, 302 against 284.

We ran the old trigram matcher on the same 20 splits. It missed in 1,005 of 2,830 settings at F1 of at least .90. With tuned thresholds it missed in 20 of 265 outputs, fewer than the embedding, and it was still wrong at least once on 12 of the 20 splits. No level of disclosure proved any of the 20.

\section{What an evaluator should publish}\label{sec:rule}
An evaluator who has the reference partition should publish $N$, or the ratio $K/N$. That one number ends the discussion, and it costs nothing. We would like to see it printed next to every F1.

When $N$ cannot be released, publish these fourteen numbers:
\begin{enumerate}
\item the record count $D$ and the reported cluster count $K$,
\item record-weighted B-cubed precision and recall, to at least three decimals,
\item the size $M$ of the largest reported cluster,
\item the number of reported clusters of each size from 2 to 10, zeros included.
\end{enumerate}
State how singletons are treated, that the scores average over records, and when the reference partition was built. The date matters because entities change while records sit still. \citet{chaudhary2026stale} followed households in a voter register for eight years. The old file still contained the current address of 83.1\% of the people who remained registered, and the household it returned was exactly right for only 32.2\% of those matches. Scores against an old reference can be wrong about today's file for the same reason. By Theorem~\ref{thm:partial} this list determines the whole replication interval, and Table~\ref{tab:signs} shows what it buys. On our grid it proves 141 of 226 failures, where the scores and totals prove 71. Rounding the scores to three decimals leaves the 141 unchanged. Twelve of the fourteen numbers come from the system's own output and need no labeled data.

If $N$ is confidential, run the bounds before publishing. For the best Febrl 3 setting in Table~\ref{tab:winners} these numbers leave one possible count. MUC or entity-based CEAF scores printed beside $D$ and $K$ give $N$ exactly (Section~\ref{sec:weights}).

A reader who receives such a report should work in order of cost. Check first that the scores and the sizes describe the same file, and that both partitions use the same singleton rule. Take $K+D(R-Q)$ as a hint if the groups are small. Then look for a proof. Replace the printed scores by the corners of their rounding cell (Section~\ref{sec:coarse}) and apply~\eqref{eq:base}, and~\eqref{eq:single} where its conditions hold throughout the cell. If the verdict is still open and $M\ge12$, complete the histogram by~\eqref{eq:max}. For $M\le11$ no completion is needed, since the published sizes and the totals already fix every frequency. Use~\eqref{eq:quick} for the lower endpoint and the sorted sum in~\eqref{eq:upper} for the upper. Optimize the lower bound only if that fails too.

If every check fails, the report is inconclusive by these methods. The answer may still be in it. Report five records as two singletons and a group of three, with $Q=11/15$ and $R=3/5$. The bounds leave the counts 2 and 3 open, yet on that one file only 2 is possible, and the reported 3 is wrong. An argument on the single file, as in Section~\ref{sec:finite}, can sometimes close such a case. For a file of any size the practical next step is to audit the records.

The files in our grid are fixed and share records across thresholds, so these counts compare disclosure rules on the same outputs. They are not an estimate of how often deployed systems miscount. A score for a whole file also says little about a subgroup of it. For a subgroup, restrict both partitions and compute the scores again.

\section{Auditing a file without a reference count}\label{sec:audit}
Suppose nobody has scored the file, or the report leaves the verdict open. Then somebody has to look at records. An auditor who draws a record and finds every other record of the same entity learns that entity's size, and sizes lead straight to the count. We ask how good that direct route is, and whether the scores add anything once it is available. On our files the direct route is good and the scores add nothing we could detect.

\subsection{Sampling records and resolving entities}
For a sampled entity $i$, record its total size $T=u_i$ and the sizes $s=s_{ji}$ of its positive fragments and $t=t_j$ of their containing clusters. Define its fractional cluster credit $W$ and contributions $A,B$ to the two score losses by
\begin{equation}\label{eq:features}
 W=\sum_j s/t,\qquad A=T-\sum_j s^2/t,\qquad B=T-\sum_j s^2/T.
\end{equation}
Across the file, each reported cluster contributes one unit of credit. Therefore $\sum_i W_i=K$. From~\eqref{eq:scores}, $\sum_i A_i=D(1-Q)$ and $\sum_i B_i=D(1-R)$.

Draw records independently and uniformly with replacement and resolve the complete entity of each draw, retaining repeats \citep[Section 3.2.1]{binette2024}. The auditor needs an enumerated file of records and no list of true entities. The guarantees below assume that each sampled entity is resolved completely, including records the matching system failed to link. An entity of size $T_i$ has probability $T_i/D$ per draw, so
\begin{equation}\label{eq:records}
 \E_{\rm rec}\left(\frac1T,\frac WT,\frac AT,\frac BT\right)
 =\left(\frac ND,\frac KD,1-Q,1-R\right).
\end{equation}
Each coordinate lies in $[0,1]$. Thus $D\,\overline{1/T}$ is unbiased for $N$. The mean credit per record $K/D$ is known. Subtracting its sample deviation gives a second unbiased estimator,
\[
 K+D\,\overline Z,\qquad Z=(1-W)/T\in[-1,1].
\]
If the partitions agree, $W=1$ for every entity. Then this correction is identically zero even when $1/T$ varies. On other files subtracting the credit deviation can increase variability.

For each procedure choose the feature in advance and obtain a two-sided mean interval by Theorem~\ref{thm:audit} with uniform record draws and $\Gamma=1$. Transform its endpoints by the corresponding formula above and intersect with $[1,D]$. Neither method requires a cap on entity size. Choosing the shorter interval after observing the draws would require simultaneous error control. If bands for $A/T$ and $B/T$ are also obtained simultaneously, multiply them by $D$ to bound the two total losses and use the score rectangle of Section~\ref{sec:coarse}.

\subsection{Sampling entities and allowing for unequal selection}
Uniform sampling of true entities gives different identities. With $\mu$ denoting the uniform mean over entities,
\begin{equation}\label{eq:totals}
 N\mu_T=D,\qquad N\mu_W=K,\qquad N\mu_A=D(1-Q),\qquad N\mu_B=D(1-R).
\end{equation}
The direct count estimates $D/\overline T$ and $K/\overline W$ generally have finite-sample bias after inversion.

One way to obtain uniform entity draws without a separate frame is to accept each independent uniform record draw with probability $1/T$ after resolution. Each entity then has acceptance probability $1/D$ per attempt. Stopping after a fixed $n$ acceptances gives independent uniform entity draws with replacement. This takes $nD/N$ attempts in expectation. The all-record procedures in~\eqref{eq:records} can instead use every attempt.

More generally, let $n\ge2$ draws be independent with replacement from fixed probabilities $p_i>0$ with $\max_i p_i/\min_i p_i\le\Gamma$. For this entity analysis assume a population bound $T\le L$. Then
\[
 T\in[1,L],\quad W\in[1/M,L],\quad A\in[0,L],\quad B\in[0,L-1].
\]
The final bound uses $\sum s^2\ge T$. A sample maximum supplies no guarantee about unsampled entities. In the absence of an external bound, $L=D$ is valid but can be uninformative. The selection allowance $\Gamma$ also requires justification. It bounds relative draw probabilities, and cannot correct for entities that are impossible to sample.

\subsection{Simultaneous confidence limits}
We adapt bounded-mean betting tests \citep{waudby2024} to a fixed bound on relative selection probabilities. The weighting argument is related to the sensitivity analysis of \citet{aronow2013}.

\begin{theorem}[One sample, simultaneous inference]\label{thm:audit}
Let $n\ge2$ independent draws with replacement from a finite set have positive probabilities $p_i$ with ratio at most $\Gamma\ge1$. For any fixed feature $G_i\in[a,b]$ write $\mu_G$ for its uniform mean on that set. For observations $G_r$ test $\mu_G\le m$, $a<m<b$, with
\begin{align}
 V_m(z)&=(z-m)_+-\Gamma(m-z)_+,\\
 H(m)&=\frac1{|\mathcal F|}\sum_{f\in\mathcal F}\prod_{r=1}^n
 \left(1+\frac{f V_m(G_r)}{\Gamma(m-a)}\right),\qquad
 \mathcal F=\{2^{-j}:0\le j\le\lceil\log_2 n\rceil\}.\label{eq:test}
\end{align}
Here $z_+=\max(z,0)$. Take the supremum of $m$ with $H(m)\ge 1/\delta$ as a lower confidence limit, defaulting to $a$. Negate the observations to get an upper limit. Use the known value for a constant support. Construct bands $[l_G,v_G]$ for any prespecified finite list of features, allocating tail probabilities in advance summing to at most $\alpha$. With probability at least $1-\alpha$ all bands contain their uniform means. Projecting those bands through the applicable identities and the row hull gives a set containing $N$ with at least the same probability.
\end{theorem}
\begin{proof}
\emph{One feature.} Write $J$ for the cardinality of the sampling set ($D$ records or $N$ entities). Set $w_i=(\max_j p_j)/p_i$, so $1\le w_i\le\Gamma$. Under the null,
\[
 \E_p V_m(G)\le\E_p[w_i(G_i-m)]
   =(\max_j p_j)J(\mu_G-m)\le0.
\]
Each factor is nonnegative with expectation at most one. Independence across draws gives the same expectation bound for the product and hence the average. Markov's inequality controls rejection at the true mean. \emph{Inverting the test.} For $z\le m$ the ratio $V_m(z)/[\Gamma(m-a)]$ equals $(z-a)/(m-a)-1$. Above $m$ the same expression is divided by $\Gamma$. Both branches decrease weakly in $m$ and meet continuously. This justifies inversion. If the mean equals a support endpoint, all observations equal that endpoint and coverage follows directly. \emph{All features together.} A union bound gives simultaneous coverage despite dependence between all features on a draw. On this event the actual partition supplies feasible weights by Lemma~\ref{lem:mark} and satisfies every retained constraint. Projection therefore covers its count.
\end{proof}

\paragraph{Projection for entity samples.}
Let $Y=\langle y\rangle$ be the candidate count in the row hull of Theorem~\ref{thm:main} with the observed histogram. Impose $D/L\le Y\le D$ and, for each available feature, require
\begin{equation}\label{eq:project}
 l_GY\le C_G\le v_GY,\qquad
 (C_T,C_W,C_A,C_B)=(D,K,D-K-\langle e\rangle,D-\langle x\rangle).
\end{equation}
With $T,W$ alone, intersect their inverted bands with $[D/L,D]$ to obtain the direct interval $I$. With losses, minimize and maximize $Y$ by linear programming. An empty projection signals incompatibility. The procedure can be conservative. It uses $L$ in the supports and count bound but permits larger entities in the row hull. Each feature also allows its own adverse selection weights.

\subsection{What changes with the sampling design?}\label{sec:experiments}
We fixed the six outputs of Table~\ref{tab:winners}. For each we simulated 1,000 samples of 1,000 uniform record draws, retaining repeats. We formed separate 95\% intervals using $1/T$ and $Z$, with .025 per tail. For comparison we drew uniform entities and used size and credit jointly (Direct), with $.05/4$ per tail. The first cap $L_0$ in Table~\ref{tab:records} is a scenario value for each reference file. All six caps cover their reference maxima, with equality on Cora. The table varies the assumed cap using identical entity draws. The record intervals use no cap.

\begin{table}[h!]
\caption{Median width as a percentage of the reference count for 1,000 draws. The first two numbers are the largest true entity and the assumed cap. The four Direct columns change the cap on entity size. The final columns use uniform records.}\label{tab:records}
\centering\footnotesize\setlength{\tabcolsep}{4.5pt}
\begin{tabular}{lrrrrrrrr}\toprule
&&&\multicolumn{4}{c}{Direct, uniform entities}&\multicolumn{2}{c}{Records}\\
\cmidrule(lr){4-7}\cmidrule(lr){8-9}
File& $\max u_i$ &$L_0$ & $L_0$ &$2L_0$ &128&$D$&$1/T$&$Z$\\\midrule
\tabinput{tables/records.tex}\bottomrule
\end{tabular}
\end{table}

Coverage ranged from 99.8\% to 100\% in Table~\ref{tab:records}. Using 128 instead of 8 raised median width on CDDB from 5.48\% to 46.37\%. On Cora, doubling 64 to 128 made little difference. The record correction $Z$ reduced width relative to $1/T$ on four files, including Febrl 3, but increased it on Abt-Buy and Historical people.

\paragraph{Does the audit settle the open cases?}
We repeated the record audit 1,000 times on each of the 85 distinct outputs that Full leaves open. For the 54 outputs with error above 10\%, 1,000 draws proved the failure in 89\% of samples with $1/T$ and 93\% with $Z$. For the 20 outputs with error between 5\% and 10\% the shares were 33\% and 27\%. The other 11 outputs comply, and the audit proved it in 18\% and 12\% of samples. No sample called a compliant count a failure. A count close to the tolerance needs a larger sample.

\paragraph{When the design assumption fails.}
Take equal numbers of size-one and size-two entities. Give each size-two entity three times the draw probability of a singleton, but assume $\Gamma=2$. For $T-1$ the uniform-entity mean is $1/2$. With 100 draws and $\delta=.05$, direct evaluation of~\eqref{eq:test} at $1/2$ rejects exactly when at least 81 draws have size two. The binomial upper tail with success probability $.75$ is .09953. The guarantee holds only when the allowance covers the actual selection ratio.
\subsection{Do score losses improve a direct entity audit?}
For each of the six outputs, each $n\in\{100,1000\}$ and each of two designs, we drew 1,000 independent samples with replacement. Uniform draws use $\Gamma=1$ and reuse the 1,000-draw samples above. Tilted draws give unsplit entities ($B=0$) twice the weight of split entities and use $\Gamma=2$. When no entity splits, only the allowance changes. We used $L_0$ in both designs.

On each sample we compared losses $(A,B)$, credit $W$, Direct $(T,W)$ and all four jointly, splitting .05 equally over each procedure's tails. Both procedures using losses in Table~\ref{tab:audit} (Appendix~\ref{app:audit}) included the histogram. The Wald comparison inverts $\overline W\pm1.96\,s_W/\sqrt n$ with sample standard deviation $s_W$, ignoring selection bias. Here we intersected entity intervals with $[D/L_0,D]$. The cap comparison used the cap under test in place of $L_0$. We counted empty sets as misses of width zero in both experiments.

In Febrl 3 only two of 2,000 entities have nonunit credit. In 100 uniform draws the probability of missing both is $.999^{100}\simeq.905$. The Wald interval then collapses to 1,999. Its simulated coverage was 10.8\%. The joint interval covered in all 1,000 samples at a median width of 27.5\% of the count.

Across the 24 settings, joint coverage was 99.9--100\%. Credit alone and Direct each covered at least 99.9\%. Direct gave a narrower median interval than the joint procedure on each file at 1,000 uniform draws. These comparisons give each procedure its own 5\% error budget.

To isolate the information added by each constraint, we next held each tail at $.05/8$. We compared $T,W$ alone, all four bands with the totals inequalities in~\eqref{eq:base} and $Yl_A\le D-K$, and the full projection. Neither step improved an endpoint by more than $10^{-5}$ entities in any of the 24,000 samples. Once an auditor has measured sizes and credits, the scores are spent. This is a finding about these six files. Appendix~\ref{app:audit} constructs two samples in which the losses and the histogram do tighten the interval, so the extra information can matter.

\section{Scores that give the count away}\label{sec:weights}
The ambiguity belongs to B-cubed and to scores like it. Some other measures determine the count exactly, and the next theorem says which. The B-cubed scores use two different sums in~\eqref{eq:scores}. Here we look at measures whose precision and recall share one numerator. Write $P$ for precision in this section and retain $R$ for recall. Let $g(s)$ be a nonnegative rational weight on positive integer sizes. Define
\[
 C=\sum_{s_{ji}>0}g(s_{ji}),\qquad
 P=\frac{C}{\sum_jg(t_j)},\qquad R=\frac{C}{\sum_i g(u_i)}.
\]
We require all three sums to be positive. Some weights give ratios above one. The algebra applies to these as well. The MUC link score uses $g(s)=s-1$ \citep{vilain1995}. Pairwise scoring uses $g(s)=\binom{s}{2}$. The first counts connections needed to join a group and the second counts all its pairs.

\begin{theorem}[Worst ambiguity at a common output]\label{thm:weights}
Let $g$ be a nonnegative rational-valued function on positive integer sizes, positive somewhere, and consider only files on which all three score sums are positive. First suppose $1\le u_i\le L$ and $g(s)>0$ for some $s\le L$. Across all files with two truths giving the same $P,R$ for the same reported partition, the supremum of $|N-N'|/D$ is
\begin{equation}\label{eq:ambiguity}
 \omega_L(g)=\min_{\beta\in\mathbb R}
 \left[\max_{s\le L}\frac{1-\beta g(s)}s-
       \min_{s\le L}\frac{1-\beta g(s)}s\right].
\end{equation}
For the same class of weights and positive sums, with unrestricted sizes, $D,K,P,R$ determine the count for every file exactly when $g(s)=a+bs$ with $a\ne0$. In that case
\[
 N=\big[(P/R)(aK+bD)-bD\big]/a.
\]
\end{theorem}

\begin{proof}
\emph{Upper bound and duality.} For fixed output the denominators of precision agree, so the numerators agree and the denominators of recall agree. Let $p_s$ be the fraction of records in true entities of size $s$. Thus $N/D=\sum_s p_s/s$ and the mean of $g(s)/s$ is common to the two record distributions $p,p'$. Subtracting any multiple of this common mean gives~\eqref{eq:ambiguity} as an upper bound. To see equality, maximize $\sum_s(p_s-p'_s)/s$ over two probability vectors with just that one additional equality. Its linear programming dual has one free price $\beta$ for the equality and two constants for the unit sums. Minimizing the constants gives the displayed maximum and negative minimum. Finite linear programming duality applies and a rational primal optimum exists.

\emph{Attainment.} Realize both distributions on the same number of records by clearing denominators of $p_s/s$ and $p'_s/s$. Report each record alone. Every fragment now has size one, so the numerators agree independently of the truth. If needed, add the same intact and correctly reported group of a size with positive weight. Replicating the singleton block while using one such extra group makes its effect on the normalized difference vanish. This proves sharpness for the stated supremum, which ranges over the score pair too.

\emph{Affine weights.} For an affine weight with nonzero intercept the two denominator sums are $aK+bD$ and $aN+bD$. Their ratio gives the formula. Conversely, take $L\ge2$ large enough that $g(s)>0$ for some $s\le L$. Zero ambiguity then requires $1=\alpha s+\beta g(s)$ on $1,\ldots,L$ with $\beta\ne0$. This is the asserted affine form there. If it holds for every such $L$, sizes 1 and 2 fix the same line throughout. Otherwise the construction supplies a counterexample even at a common reported partition.
\end{proof}

For MUC this yields $N=D-(D-K)P/R$. A reader with MUC precision and recall and the two totals already has the count, although few would know it. For pairwise scores, $g(s)/s=(s-1)/2$, so at a fixed reported partition a common score pair fixes the mean true size seen by a record. At a given mean the maximum of the mean reciprocal comes from mixing sizes 1 and $L$, and the minimum from the two adjacent integers bracketing that mean, by convexity. The largest gap is attained at an integer knot and equals
\[
 \omega_L=\max_{1\le s\le L}\frac{(s-1)(L-s)}{Ls}\longrightarrow1.
\]
For the limit, take $s$ near $\sqrt L$. This worst case allows very low recall. The range at a prescribed high-scoring pair can be much smaller.

An exact-cluster score \citep{menestrina2010} and entity-based CEAF \citep{luo2005} use different numerators from our family but share denominators $K$ and $N$ between precision and recall. Hence $N=KP/R$ when the numerator is positive. A report designed for counting can exploit such an identity. Rounding and sampling still affect a ratio, especially at small recall.

\section{Open questions}\label{sec:open}
We leave five problems to whoever wants them, ourselves included.
\begin{enumerate}
\item \emph{The shortest sufficient report.} Six frequencies settle the catalog of Section~\ref{sec:cddb}. Given a histogram and two scores, what is the smallest set of frequencies whose disclosure certifies the verdict, and can it be found without trying every subset?
\item \emph{Failures near the tolerance.} Our reports prove five of 28 failures between 5\% and 10\%. Which single extra statistic, computed from the output and the reference partition and weaker than the count itself, would settle most of the rest?
\item \emph{Exact counts on one file.} Theorem~\ref{thm:finite} decides attainability in polynomial time when the largest cluster and the recall loss are both bounded. The complexity without those bounds is open.
\item \emph{Knowing which records could match.} Our bounds let any two records belong together. Blocking rules, time stamps and geography forbid most pairs. How far do such constraints narrow the range?
\item \emph{Carrying a score to another file.} An advertiser gets scores from a truth set and applies the graph to a campaign. Bounding reach there needs a statement about how the scores transfer from one population to the other. This is the problem we started with. With the count bounds in hand it can now be posed properly.
\end{enumerate}

\section{Conclusion}
B-cubed precision and recall do not grade a count. A system can reach an F1 of .90 and still be wrong about how many entities it found. On our benchmark files more than a third of the settings that reached it were wrong by more than 5\%. The report can often be made to confess. One completion of a partial histogram gives both sharp bounds under replication, and fourteen published numbers prove nearly every failure that the full histogram can. What they miss is most of the errors just beyond the tolerance. Those cases need an audit, and near the tolerance the sample has to be large.

If you buy or run a matching system, do not read a high F1 as a good count. Ask for the true count on the file that was scored. If you can't get it, ask for the fourteen numbers in Section~\ref{sec:rule} and run the bounds yourself. A verdict left open is not a pass. It means somebody has to look at records.

We started with a question about reach. These bounds answer it for the file that was scored. Carrying that answer to a live campaign is a different problem, and it is still open.

\section*{Data and code availability}
The package is at \url{https://github.com/methodtrace/2026-entity-count-bounds}, release 1.0.0, and is archived at \url{https://doi.org/\artifactdoi}. It includes the aggregate fragment patterns, assignment digests, rational certificates, decision records, simulations and code to rebuild every table and figure. One command rebuilds the results and compares them with the released files byte for byte. The neural matchers of Section~\ref{sec:current} are the exception. Their scores change with the processor, and retraining the classifier can change its output. For those the package stores the fragment patterns and the script that ran the models, and everything after that step is exact. Simulated quantities are stored to six decimals. The raw-data checks use pinned public sources \citep{pyjedai,splinkdata}. The package contains no raw record values. The code is licensed under Apache 2.0 and the result files under CC BY 4.0.

\section*{Competing interests}
The authors declare no competing interests.

\section*{AI use}
The authors are responsible for every mathematical claim. They used Claude Opus (Anthropic) for an early literature search, and then for help with simulation code and drafting the manuscript. The authors directed the work, checked the proofs and the results, and take full responsibility for the content of this paper.

\bibliographystyle{ACM-Reference-Format}
\bibliography{refs}

\appendix
\section{More on the entity audit}\label{app:audit}
\begin{table}[h!]
\caption{Audit results in percent. Coverage is the fraction containing $N$. Width is median interval length divided by $N$. Uniform draws use $\Gamma=1$. Tilted draws use $\Gamma=2$.}\label{tab:audit}
\centering\footnotesize\setlength{\tabcolsep}{3.5pt}
\begin{tabular}{lrrrrrrrrr}\toprule
&&\multicolumn{2}{c}{Uniform, 100}&\multicolumn{4}{c}{Uniform, 1,000}&\multicolumn{2}{c}{Tilted, 1,000}\\
\cmidrule(lr){3-4}\cmidrule(lr){5-8}\cmidrule(lr){9-10}
&&\multicolumn{2}{c}{Coverage}&\multicolumn{4}{c}{Width}&Wald&Joint\\
File & $L_0$ & Wald & Joint & Scores & Credit & Direct & Joint & cover & width\\\midrule
\tabinput{tables/audit.tex}\bottomrule
\end{tabular}
\end{table}

\paragraph{When do losses help?}
At fixed bands and $Y\in I$, intersect $[0,D]\times[0,D-K]$ with
\[
 [D-v_BY,D-l_BY]\times[D-K-v_AY,D-K-l_AY].
\]
An empty rectangle excludes $Y$. Otherwise denote the coordinate limits by $X_{\min},X_{\max},E_{\min},E_{\max}$. The candidate survives exactly when
\[
 N_-(X_{\min},E_{\max})\le Y\le N_+(X_{\max},E_{\min}),
\]
where the functions are the row optima of Theorem~\ref{thm:main}, extended to $X=0$ by erasing all marks. Indeed the monotonicities in Section~\ref{sec:coarse} locate the two extrema over the rectangle. Convexity of the restricted row hull fills the interval between them. Thus a nonempty $I$ is unchanged if and only if both endpoints survive, since the joint projection is convex.

\paragraph{Two samples where the extra information matters.}
Use uniform draws with replacement, $L=2$ and $.05/8$ per tail. In each of 500 triples report $ab|c$ with truth $ac|b$. Then $D=1500$, $K=N=1000$. Draw 238 pairs and 262 singletons. Their respective $(T,W,A,B)$ are $(2,1.5,.5,1)$ and $(1,.5,.5,0)$. The direct interval is $[960.22,1077.80]$. Constant precision loss gives $l_A\simeq.49271$, so $Y\le500/l_A$ reduces the upper end to 1014.79. This puts the interval inside $[1000/1.05,1000/.95]$. With its own $.05/4$ per tail Direct gives $[963.24,1074.22]$. The gain follows from the totals. For either new endpoint $Y$, split every cluster into singletons and mark all parts in a fraction $Y/D$ of the rows of each size. This gives $C_A=500$ and $C_B=D-Y$, satisfying both bands.

Now report 499 triples each containing a true pair and singleton, and one cluster of six containing three pairs. Draw 499 singletons, 499 pairs from triples and two pairs from the six. The direct and maximum-only joint intervals are both $[962.62,1042.50]$. The maximum-only completion has $1497/5$ singletons and $1003/5$ sixes. Mark every part. At either direct endpoint $Y$, mixtures of one- and six-part rows for the sixes give loss $Y-K$. Mixing $(4,1,1)$ and $(3,1,1,1)$ instead gives loss $Y-1497/5$. These bracket the allowed loss $2Y/3$ and both constructions have zero recall loss.

The full histogram raises the lower end to 977.12. Indeed $y\ge 1+3(t-1-e)/4-(t-x)$ on triples, with a possible deficit of $5/4$ on the six. Summing yields $Y\ge(500-5/4)/(1-3l_A/4+v_B)$. To reach this lower limit, mark both parts of a $3+3$ split in the six. Split $3(l_AY-3)/4$ triples into $2+1$ and leave the rest intact. Mark everything except one singleton in $v_BY$ of the split triples, using fractional rows. This gives $C_A=l_A Y$, $C_B=v_B Y$ and $Y$ marks. At the upper end use $2+2+2$ in the six, $2+1$ in each triple and split $Y-1001$ of these pairs, marking every part. At $.05/4$ per tail Direct gives $[964.45,1040.32]$, compared with $[977.12,1042.50]$ for the joint interval at $.05/8$. At equal overall error budgets the lower limit improves and the upper limit worsens. The code brackets the test inversions by integer arithmetic and checks the row inequalities and endpoint mixtures.

\input{capped}
\end{document}

%% file: figures/cddb.tex
\definecolor{mcbound}{HTML}{0A5FB4}
\definecolor{mcbroad}{HTML}{97A3A9}
\definecolor{mcdot}{HTML}{E64F00}
\definecolor{mcfail}{HTML}{EFF4F6}
\definecolor{mcrule}{HTML}{79858A}
\begin{tikzpicture}[font=\footnotesize]
\fill[mcfail] (3.5139,0.0000) rectangle (5.7500,1.7600);
\draw[dashed] (3.5139,0.0000) -- (3.5139,1.7600);
\draw[mcrule] (0.0000,0.0000) -- (5.7500,0.0000);
\draw[mcrule] (0.3194,0.0000) -- ++(0,-0.07) node[below,black] {0};
\draw[mcrule] (1.5972,0.0000) -- ++(0,-0.07) node[below,black] {2};
\draw[mcrule] (2.8750,0.0000) -- ++(0,-0.07) node[below,black] {4};
\draw[mcrule] (3.5139,0.0000) -- ++(0,-0.07) node[below,black] {5};
\draw[mcrule] (4.1528,0.0000) -- ++(0,-0.07) node[below,black] {6};
\draw[mcrule] (5.4306,0.0000) -- ++(0,-0.07) node[below,black] {8};
\node[anchor=base west] at (0.0000,1.9100) {\textbf{Threshold 0.45}\quad F1 0.9596};
\node[anchor=east] at (-0.1000,1.5400) {Totals};
\draw[mcbound,line width=2pt] (0.2733,1.5400) -- (5.3739,1.5400);
\draw[mcbound,line width=1pt] (0.2733,1.4400) -- ++(0,0.2);
\draw[mcbound,line width=1pt] (5.3739,1.4400) -- ++(0,0.2);
\filldraw[mcdot,draw=white,line width=0.5pt] (5.2650,1.5400) circle[radius=0.085];
\node[anchor=east] at (-0.1000,1.1000) {Max};
\draw[mcbound,line width=2pt] (0.7409,1.1000) -- (5.3730,1.1000);
\draw[mcbound,line width=1pt] (0.7409,1.0000) -- ++(0,0.2);
\draw[mcbound,line width=1pt] (5.3730,1.0000) -- ++(0,0.2);
\filldraw[mcdot,draw=white,line width=0.5pt] (5.2650,1.1000) circle[radius=0.085];
\node[anchor=east] at (-0.1000,0.6600) {Short};
\draw[mcbound,line width=2pt] (3.7608,0.6600) -- (5.3730,0.6600);
\draw[mcbound,line width=1pt] (3.7608,0.5600) -- ++(0,0.2);
\draw[mcbound,line width=1pt] (5.3730,0.5600) -- ++(0,0.2);
\filldraw[mcdot,draw=white,line width=0.5pt] (5.2650,0.6600) circle[radius=0.085];
\node[anchor=east] at (-0.1000,0.2200) {Full};
\draw[mcbound,line width=2pt] (3.8431,0.2200) -- (5.3730,0.2200);
\draw[mcbound,line width=1pt] (3.8431,0.1200) -- ++(0,0.2);
\draw[mcbound,line width=1pt] (5.3730,0.1200) -- ++(0,0.2);
\filldraw[mcdot,draw=white,line width=0.5pt] (5.2650,0.2200) circle[radius=0.085];
\fill[mcfail] (10.0139,0.0000) rectangle (12.2500,1.7600);
\draw[dashed] (10.0139,0.0000) -- (10.0139,1.7600);
\draw[mcrule] (6.5000,0.0000) -- (12.2500,0.0000);
\draw[mcrule] (6.8194,0.0000) -- ++(0,-0.07) node[below,black] {0};
\draw[mcrule] (8.0972,0.0000) -- ++(0,-0.07) node[below,black] {2};
\draw[mcrule] (9.3750,0.0000) -- ++(0,-0.07) node[below,black] {4};
\draw[mcrule] (10.0139,0.0000) -- ++(0,-0.07) node[below,black] {5};
\draw[mcrule] (10.6528,0.0000) -- ++(0,-0.07) node[below,black] {6};
\draw[mcrule] (11.9306,0.0000) -- ++(0,-0.07) node[below,black] {8};
\node[anchor=base west] at (6.5000,1.9100) {\textbf{Threshold 0.50}\quad F1 0.9710};
\draw[mcbound,line width=2pt] (6.7743,1.5400) -- (10.4692,1.5400);
\draw[mcbound,line width=1pt] (6.7743,1.4400) -- ++(0,0.2);
\draw[mcbound,line width=1pt] (10.4692,1.4400) -- ++(0,0.2);
\filldraw[mcdot,draw=white,line width=0.5pt] (10.3808,1.5400) circle[radius=0.085];
\draw[mcbound,line width=2pt] (7.0502,1.1000) -- (10.4683,1.1000);
\draw[mcbound,line width=1pt] (7.0502,1.0000) -- ++(0,0.2);
\draw[mcbound,line width=1pt] (10.4683,1.0000) -- ++(0,0.2);
\filldraw[mcdot,draw=white,line width=0.5pt] (10.3808,1.1000) circle[radius=0.085];
\draw[mcbound,line width=2pt] (9.2306,0.6600) -- (10.4683,0.6600);
\draw[mcbound,line width=1pt] (9.2306,0.5600) -- ++(0,0.2);
\draw[mcbound,line width=1pt] (10.4683,0.5600) -- ++(0,0.2);
\filldraw[mcdot,draw=white,line width=0.5pt] (10.3808,0.6600) circle[radius=0.085];
\draw[mcbound,line width=2pt] (9.2705,0.2200) -- (10.4683,0.2200);
\draw[mcbound,line width=1pt] (9.2705,0.1200) -- ++(0,0.2);
\draw[mcbound,line width=1pt] (10.4683,0.1200) -- ++(0,0.2);
\filldraw[mcdot,draw=white,line width=0.5pt] (10.3808,0.2200) circle[radius=0.085];
\node at (6.1250,-0.7000) {Undercount as a percentage of the candidate count};
\draw[mcbound,line width=2pt] (1.8000,-1.1500) -- ++(0.6,0) node[right,black] {Certified range};
\fill[mcdot] (5.6000,-1.1500) circle[radius=0.085] node[right=2pt,black] {Reference error};
\draw[dashed] (8.7000,-1.1500) -- ++(0.6,0) node[right] {5\% boundary};
\end{tikzpicture}

%% file: finite.tex
\paragraph{A hole in the finite set.}
Consider two reported clusters of sizes 2 and 6 with $Q=3/8$ and $R=5/6$. The precision excess is 1. If the first cluster stays intact, the second must consist of six singleton fragments. If the first splits, the second must have shape $(2,2,2)$ or $(3,1,1,1)$, since $\sum s(s-1)=6$ there. Each entity crossing the two clusters with parts $a,c$ contributes $2ac/(a+c)\ge1$ to the recall loss $D(1-R)=4/3$. Hence exactly one crosses, with sizes 1 and 2. This rules out the last shape. In the first two cases the crossing is possible and reduces the fragment count by one. The only answers are 6 and 4. Five is possible per copy by mixing the two files, but impossible on one file.

\begin{theorem}[Exact counts with few splits]\label{thm:finite}
For fixed $M$ and $b=\lfloor D(1-R)\rfloor$, feasibility at any specified integer count and both count extrema on the original histogram can be computed in time polynomial in the bit length of the histogram and rational scores.
\end{theorem}
\begin{proof}
\emph{Few split entities.} An entity meeting $l\ge2$ clusters contributes $l-1$ to $F-N\le b$. Since $l\le2(l-1)$, all split entities use at most $2b$ fragments altogether.

\emph{Enumerating them.} Enumerate multisets of at most $2b$ reported clusters of sizes at most $M$, partition each into fragments, and group a subset of the fragments into all the split entities. Each group must use at least two distinct clusters and at most one fragment from each. Require that each enumerated cluster participates, that their frequencies fit the histogram and that the groups account for the exact recall loss. Give every remaining fragment in these clusters its own entity. There are only a bounded number of choices for fixed $M,b$.

\emph{The rest of the file.} For each choice subtract its histogram, excess and count. Every further fragment must be a separate entity. Use a nonnegative integer variable $z_{t,p}$ for the number of remaining clusters of size $t$ having partition $p$. The sums over $p$ must fit the remaining histogram, and $\sum_{t,p}z_{t,p}\sum_{s\in p}s(s-1)/t$ must equal the remaining excess. The additional count is $\sum_{t,p}z_{t,p}|p|$. Every solution constructs a file and every file occurs in the enumeration. After clearing denominators the number of variables is bounded in terms of $M$ alone. Fixed-dimensional integer programming \citep{lenstra1983} decides feasibility, with the count set to a given value or only bounded by it. Binary search on the condition that the count is at most $c$ gives the smallest count, and the reverse condition gives the largest.
\end{proof}

\paragraph{Compliance from totals, exact counts from sizes.}
On Restaurant (merge-center at .50), $D=864$, $K=719$, $\Delta=2431/63$ and $\Lambda=1$. Equation~\eqref{eq:single} gives $[719,756]$ from these numbers alone. This certifies compliance since $719/756>.95$. In contrast, rounding the full replication interval $[46957/63,15907/21]$ inwards leaves integers 746 through 757. Applying the same single-file check removes 757.

The exact set is 746 through 754. Unit recall loss forces just one split entity with two fragments of sizes $a,c$ satisfying $2ac/(a+c)=1$, hence $a=c=1$. The reported frequencies at sizes $1,2,3,4,7,9$ are $598,109,8,2,1,1$. For any choice of row shapes, join two singleton clusters and give each remaining fragment a separate entity. Then $N=F-1$. Starting with $(0,0)$, add $(252\sum_{s\in p}s(s-1)/t,|p|)$ for each partition $p$ of the next cluster, retaining distinct sums. The multiplier 252 clears all denominators. At first coordinate $252E=26816$ the second coordinates are exactly 747 through 755.

\paragraph{A finite lower bound.}
If $h_t=1$, put $H=\operatorname{lcm}\{j:h_j>0,\ j\ne t\}$ (empty value 1). All other excess denominators divide $H$, so the unique row must have $H(E-S/t)$ integral for $S=\sum s(s-1)$. In~\eqref{eq:dual} minimize its price over all shapes satisfying this restriction. For each part $s$ the cheaper marking costs $\min(0,1-as)-bs(s-1)/t$. Adding parts while tracking mass and $S$ modulo $t/\gcd(t,H)$ gives the restricted minimum. The short lists alone need not suffice.

On Cora (merge-center at .40), $K=44$. At prices $(3187/5384,-495/2692)$ the lower bound is $45.93318$ to five decimals. Sizes 25 and 65 require $S\equiv2\pmod5$ and $S\equiv3\pmod{13}$, respectively. Their price increases $99/3365$ and $334/8749$ raise the bound to $436782622261/9495114720$, just $0.000774$ above 46 to six decimal places. Thus $N\ge47$ and $44/47<.95$. This is an exact-score calculation on a highly concentrated output. A single cluster contains 990 of the 1,295 records.

%% file: capped.tex
\section{A hard bound on true entity size}\label{sec:capped}
An actual size bound $L$ can also constrain the whole-file analysis. Lemma~\ref{lem:mark} can construct arbitrarily large entities. The following alternative preserves the cap and, unlike the unrestricted construction, attains both endpoints after finite replication.

\begin{theorem}[Two bounded partitions]\label{thm:capped}
For each reported size $t$ take nonnegative frequencies $a_{t,p}$ over integer partitions $p$ of $t$ into parts at most $L$, summing to $h_t$. For each true size $u\le L$ take frequencies $b_{u,q}$ over partitions $q$ of $u$ into parts at most $M$. Write $m_s(p)$ for the multiplicity of part $s$ and $v(p)=\sum_s m_s(p)s^2$. Impose
\begin{align}
 \sum_{t,p}a_{t,p}m_s(p)&=\sum_{u,q}b_{u,q}m_s(q)
          &&(1\le s\le\min\{L,M\}),\\
 \sum_{t,p}a_{t,p}v(p)/t&=DQ,\qquad
 \sum_{u,q}b_{u,q}v(q)/u=DR. &&
\end{align}
For feasible rational inputs, the minimum and maximum of any linear function of the frequencies are attained by actual partitions after replication, with the objective expressed per copy.
\end{theorem}

\begin{proof}
\emph{Matching parts.} Every file satisfies these equations. Conversely take a rational vertex and clear denominators. Match equal-size parts from the two sides. Each matched pair is an edge with that many records, but a reported cluster and a true entity might have several edges between them. Let $m$ be the maximum multiplicity. Make $m$ copies of each vertex. Number the edges between each fixed pair from zero. For edge number $r$, join reported copy $z$ to true copy $(z+r)\bmod m$ for each $z$. \emph{Checking the copies.} Each copy has the specified parts and meets each opposite copy at most once. Giving each edge its records therefore realizes precisely the required intersections. The feasible set is bounded since the balance equations fix total record mass. Both extrema occur at vertices whenever the program is feasible.
\end{proof}

For the count use the objective $\sum_{u,q}b_{u,q}$. We generated columns by assigning each part $s$ a reward $w_s$ from the dual prices, including its score contribution. For each allowed row size $t$, the recurrence $V(0)=0$, $V(j)=\max_{s\le j}\{w_s+V(j-s)\}$ over allowed parts gives the best partition. We recovered rational feasible plans and checked the dual inequalities by integer recurrences. All twelve count extrema are exact fractions, each with a feasible plan and dual prices that give the same value.

With the six scenario caps from Table~\ref{tab:records} and exact scores from Table~\ref{tab:winners}, the two unresolved cases remain open. For Historical people the lower bound rises from 3,407.3 to 3,673.3 and the upper falls from 15,725.4 to 15,329.6. The interval still contains the reported 9,144. These are conditional calculations. The audit projection in~\eqref{eq:project} uses the cap only on supports and counts.